\documentclass[pdflatex,sn-mathphys]{sn-jnl}

\usepackage{graphicx}
\usepackage{multirow}
\usepackage{manyfoot}
\usepackage{amsmath,amssymb,amsfonts}
\usepackage{amsthm}
\usepackage{booktabs}
\usepackage{xcolor}
\usepackage{tikz}
\usetikzlibrary{arrows.meta,positioning,calc}

\theoremstyle{thmstyleone}
\newtheorem{proposition}{Proposition}
\theoremstyle{thmstyletwo}
\newtheorem{observation}{Numerical observation}
\newcommand{\Reff}{R_{\mathrm{eff}}}
\newcommand{\eps}{\varepsilon}

\begin{document}

\title[Silent periods in a tuberculosis-inspired contagion model]{Latency, reinfection and reactivation: silent periods between outbreaks in a tuberculosis-inspired contagion model}

\author*[1]{\fnm{Francisco J.} \sur{Mu\~noz}}\email{fcomunoz@alumnos.upm.es}
\author[1]{\fnm{Juan Carlos} \sur{Nu\~no}}\email{juancarlos.nuno@upm.es}
\author[2,3]{\fnm{Luca} \sur{Meacci}}\email{luca.meacci@unifi.it}

\affil*[1]{\orgdiv{Departamento de Matem\'atica Aplicada}, \orgname{Universidad Polit\'ecnica de Madrid}, \orgaddress{\postcode{28040}, \city{Madrid}, \country{Spain}}}
\affil[2]{\orgdiv{Dipartimento di Matematica e Informatica ``Ulisse Dini''}, \orgname{Universit\`a degli Studi di Firenze}, \orgaddress{\street{Viale Morgagni 67/a}, \postcode{50134}, \city{Firenze}, \country{Italy}}}
\affil[3]{\orgdiv{Dipartimento di Ingegneria dell'Informazione (DINFO)}, \orgname{Universit\`a degli Studi di Firenze}, \orgaddress{\street{Via di S. Marta 3}, \postcode{50139}, \city{Firenze}, \country{Italy}}}

\abstract{We present a mathematical study of a minimal contagion model inspired by the natural history of tuberculosis, with primary progression, latent infection, exogenous reinfection and demographic renewal, extended by endogenous reactivation, partial protection of latent hosts, imperfect immunity after recovery and disease-induced mortality. We give the endemic equilibria in closed form and characterise exactly when the threshold bifurcation is backward. When the disease is short compared with the host lifetime, the model produces large outbreaks separated by long silent periods, and we obtain three main results. First, reactivation eliminates the entry--exit mechanism that otherwise controls the silence: the next outbreak follows shortly after the effective reproduction number returns to one, and the silence becomes far shallower, allowing the cycles to persist in finite populations. Second, reinfection of recovered hosts destroys the oscillations once reinfection alone can sustain transmission without births, whereas waning immunity only shifts the oscillatory region. Third, partial protection of latent hosts has a small effect: without reactivation the oscillation boundary is explicit, and outbreaks recur provided that the latent route remains more likely than direct progression. Without the extensions, the Hopf bifurcation changes from subcritical to supercritical at a fast-progression probability of exactly one quarter. With values typical of untreated tuberculosis, an introduction into a naive population produces a large outbreak, a silent period of about thirty years and damped waves; treatment moves the system towards recurrent outbreaks only if cured patients are well protected against reinfection.}



\maketitle

\section{Introduction}

Most people infected with \emph{Mycobacterium tuberculosis} never develop disease. A small fraction progresses to active, infectious tuberculosis within a year or two (primary or fast progression); the rest carry a latent infection that may later reactivate (endogenous reactivation) or progress after a new infection from another case (exogenous reinfection) \citep{VynnyckyFine1997,Blower1995,Feng2000,CastilloChavezSong2004}. Latent infection protects partially against reinfection: in a meta-analysis, latently infected individuals had a 79\% lower risk of progressive disease after reinfection than uninfected individuals \citep{Andrews2012}. People who have been successfully treated, on the other hand, are \emph{more} likely than the general population to develop disease after reinfection \citep{Verver2005,Gomes2012}. Untreated active tuberculosis lasts about two to three years and kills about half of those affected \citep{Tiemersma2011,Ragonnet2021,Styblo1985}.

Mathematical models of tuberculosis built on this natural history have shown that its epidemics are slow, rising and falling over one or several centuries \citep{Blower1995}, and that exogenous reinfection can produce a backward bifurcation, so that the infection may persist with a basic reproduction number below 1 \citep{Feng2000}. An epidemic is possible through exogenous reinfection alone, without endogenous reactivation \citep{Schinazi2003}, and reinfection also shapes local transmission on contact networks \citep{Cohen2007}. Most of these studies concern equilibria and long-term trends. Here we are interested in a different feature of the dynamics: the possibility that the infection recurs as large outbreaks separated by long \emph{silent periods}, in which the number of infectious hosts becomes extremely small, and in what controls the length and depth of the silence.

The model is not intended as a realistic description of tuberculosis epidemiology: it has no age structure or heterogeneity, and its outbreaks are much larger than those observed. It is a minimal mechanism, inspired by tuberculosis, whose dynamics we analyse mathematically. It keeps four ingredients: primary progression, latent infection, exogenous reinfection and demographic renewal; and we add the three features that distinguish tuberculosis from the simplest version of this structure: endogenous reactivation, partial protection of latent hosts, and imperfect immunity after recovery, together with disease-induced mortality. We call \emph{core model} the simplest version, without reactivation, with latent hosts fully susceptible to reinfection and with lifelong immunity; its equations coincide with a two-stage contagion model proposed by \citet{Katriel2019} for social contagion. In the core model, as we show in Section~\ref{sec:cycles} and Appendix~\ref{app:law}, the silence between outbreaks is an entry--exit (delayed loss of stability) phenomenon \citep{Neishtadt1987,DeMaesschalck2016,Jardon2021}, and its depth grows exponentially with the ratio between host lifetime and duration of disease. The core model is the reference against which we measure what the tuberculosis ingredients change.

Our three main results concern these ingredients. Endogenous reactivation eliminates the entry--exit mechanism. Reinfection of recovered hosts destroys the oscillations. Partial protection of latent hosts has a relatively small effect. Behind these results there is a dynamical picture that does not depend on tuberculosis. We identify the entry--exit (delayed loss of stability) mechanism that sets the length and depth of the silence; we show that reactivation replaces it by a floor, below which the infectious class cannot fall, so that the silence ends at a threshold; and we obtain an explicit criterion for reinfection to become self-sustaining on the fast time scale, which removes the slow--fast structure altogether. Beyond tuberculosis, the paper thus provides a general dynamical explanation of recurrent outbreaks in contagion processes with latency, reinfection, reactivation and imperfect immunity. To our knowledge, this is the first analytical explanation of long silent intervals in such models as an entry--exit phenomenon. We also obtain the Hopf boundary in closed form, and the first Lyapunov coefficient of the core model in closed form: the bifurcation changes from subcritical to supercritical exactly at $p=1/4$, a transition that, as far as we know, has not been reported before.

Section~\ref{sec:model} introduces the model and its limits, and Section~\ref{sec:equilibria} its equilibria and threshold structure. Section~\ref{sec:cycles} describes the regions with outbreak cycles and the silent period of the core model. Sections~\ref{sec:reactivation}--\ref{sec:latent} present the three results, Section~\ref{sec:finite} discusses finite populations, Section~\ref{sec:tb} considers tuberculosis-like parameter values and treatment, and Sections~\ref{sec:discussion} and~\ref{sec:conclusions} discuss and conclude.

\section{A minimal tuberculosis-inspired model}\label{sec:model}

\begin{figure}[t]
\centering
\begin{tikzpicture}[>=Stealth,
  box/.style={draw, rounded corners=3pt, minimum width=1.3cm, minimum height=0.9cm, font=\small},
  lab/.style={font=\scriptsize, midway}]
\node[box] (S0) {$s_0$};
\node[box, right=3.2cm of S0] (I) {$i$};
\node[box, below=2.0cm of $(S0)!0.5!(I)$] (S1) {$s_1$};
\node[box, right=3.2cm of I] (R) {$r$};
\draw[->] (S0) -- node[lab, above] {$p\,\beta i/N$} (I);
\draw[->] (S0) -- node[lab, left, xshift=-2pt] {$(1-p)\beta i/N$} (S1);
\draw[->] (S1) -- node[lab, right, xshift=2pt] {$\sigma\beta i/N + h$} (I);
\draw[->] (I) -- node[lab, above] {$(1-\phi)\gamma$} (R);
\draw[->, dashed] (R.south) |- node[lab, below, pos=0.75] {$(1-p)\sigma_R\beta i/N$} (S1.east);
\draw[->, dashed] (R.north) to[bend right=25] node[lab, above] {$p\,\sigma_R\beta i/N$} (I.north);
\draw[->, dashed] (R.north) to[bend right=35] node[lab, above] {$\omega$} (S0.north);
\draw[<-] (S0.west) -- ++(-0.9,0) node[left, font=\scriptsize] {$\Lambda=\mu$};
\draw[->] (I.east) ++(0,-0.25) -- ++(0.9,-0.8) node[below right, font=\scriptsize, inner sep=1pt] {$\phi\gamma$ (death)};
\end{tikzpicture}
\caption{Compartments and transitions of model \eqref{eq:model}: naive ($s_0$), latently infected ($s_1$), infectious ($i$) and recovered ($r$) hosts. Every class also dies at rate $\mu$ (not drawn). Dashed: imperfect immunity after recovery. The core model is the limit $h=0$, $\sigma=1$, $\sigma_R=\omega=\phi=0$.}
\label{fig:diagram}
\end{figure}
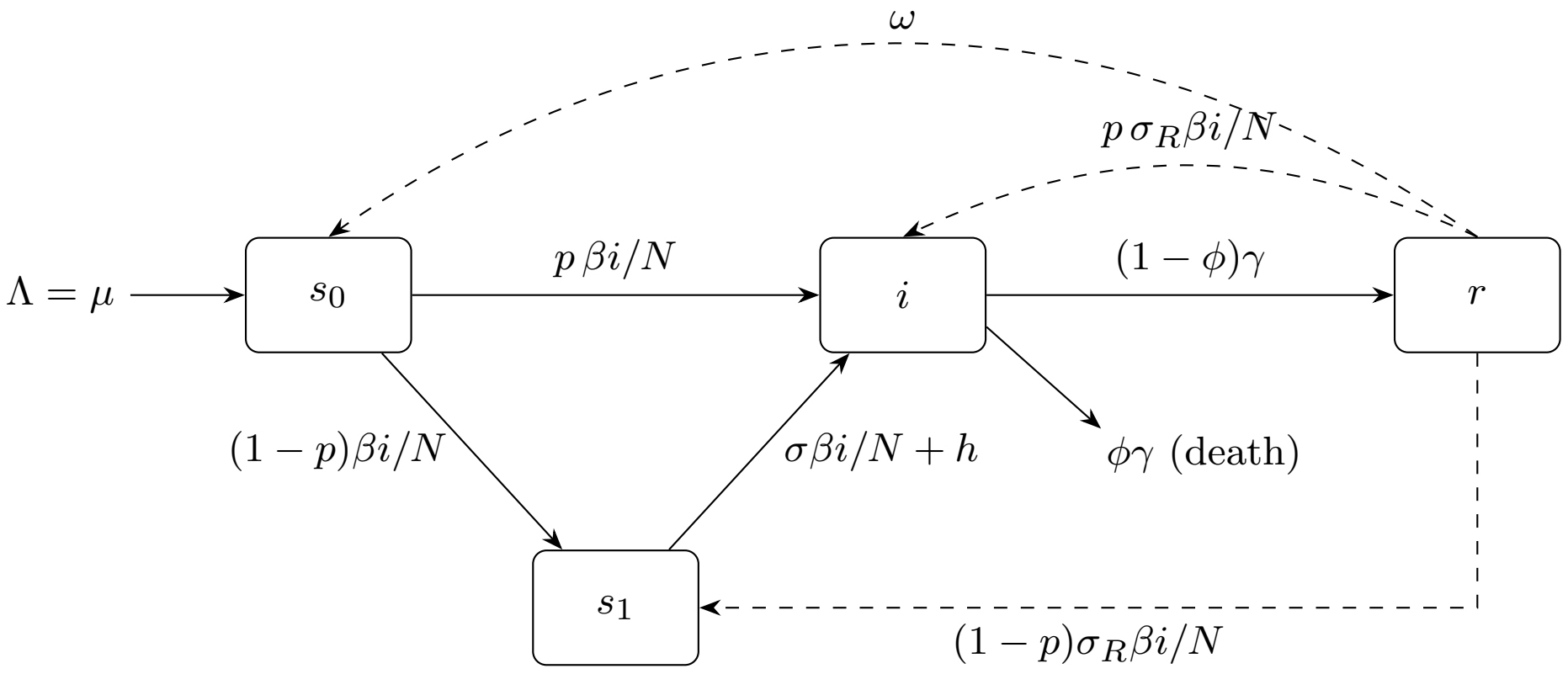

Let $s_0$, $s_1$, $i$ and $r$ be the numbers of naive (never infected), latently infected (infected but not infectious), infectious and recovered hosts, in units of the initial population size, and $N=s_0+s_1+i+r$. Infectious hosts make effective contacts at rate $\beta$. A contact infects a naive host, and the new infection becomes active (primary progression) with probability $p$ or latent with probability $1-p$. Latent hosts become infectious after exogenous reinfection, with relative efficacy $\sigma$, or by endogenous reactivation at rate $h$. Active disease ends at rate $\gamma$, by death with probability $\phi$ or by recovery. Recovered hosts are immune, but may be reinfected with relative efficacy $\sigma_R$, in which case the new infection again progresses with probability $p$ and becomes latent otherwise; their immunity may also wane at rate $\omega$. Hosts die of other causes at rate $\mu$, and births occur at the constant rate $\Lambda=\mu$, so that $N=1$ when there are no disease-induced deaths. The model (Fig.~\ref{fig:diagram}) reads
\begin{equation}\label{eq:model}
\begin{aligned}
\dot s_0 &= \mu - \lambda s_0 - \mu s_0 + \omega r,\\
\dot s_1 &= (1-p)\lambda s_0 - \sigma\lambda s_1 - (h+\mu)s_1 + (1-p)\sigma_R\lambda r,\\
\dot i &= p\lambda s_0 + \sigma\lambda s_1 + h s_1 + p\sigma_R\lambda r - (\gamma+\mu)\,i,\\
\dot r &= (1-\phi)\gamma i - (\mu+\omega) r - \sigma_R\lambda r,
\end{aligned}
\qquad \lambda=\frac{\beta i}{N}.
\end{equation}
The exogenous reinfection term is that of \citet{Feng2000}; a reinfected latent host becomes infectious immediately, without a further latent period. Tuberculosis models often also split the latent class into recent and remote infection and use age-dependent rates \citep{VynnyckyFine1997,Blower1995}; we do not, since our aim is the dynamical mechanism.

\paragraph{Dimensionless parameters.} We use the time $\tau=(\gamma+\mu)t$ and
\begin{equation}\label{eq:params}
\delta=\frac{\beta}{\gamma+\mu},\qquad \eps=\frac{\mu}{\gamma},\qquad \kappa=\frac{\mu}{\gamma+\mu}=\frac{\eps}{1+\eps},\qquad \theta=\frac{h}{\mu}.
\end{equation}
$\delta$ is the number of infections a case would produce in a naive population, $\eps$ the ratio between the duration of disease and the host lifetime, and $\theta/(1+\theta)$ the probability that a latent host reactivates before dying. The basic reproduction number is
\begin{equation}\label{eq:R0}
R_0=\delta\Big[p+(1-p)\frac{\theta}{1+\theta}\Big],
\end{equation}
the sum of the primary route, $\delta p$, and the reactivation route. Exogenous reinfection does not enter $R_0$, because it needs a second case. The equation for $i$ can be written
\begin{equation}\label{eq:logi}
\frac{d\ln i}{d\tau}=\Reff-1+\frac{\kappa\theta\,s_1}{i},\qquad \Reff=\frac{\delta}{N}\big(p s_0+\sigma s_1+p\sigma_R r\big),
\end{equation}
where $\Reff$ is the reproduction number by contact. A latent host weighs $\sigma/p$ times as much as a naive one in $\Reff$, because one further contact can make it infectious.

\paragraph{Limits.} The core model is the limit $\theta=0$, $\sigma=1$, $\sigma_R=\omega=\phi=0$, where $R_0=\delta p$ and $\ln i$ grows exactly when $\Reff>1$; it is the temporary-adoption model of \citet{Katriel2019}, written here in epidemiological terms. A model with exogenous reinfection alone, without reactivation, is the case studied by \citet{Schinazi2003}. The classical SIR model with demography is $p=1$.

\section{Equilibria and threshold structure}\label{sec:equilibria}

Without disease-induced deaths and with lifelong immunity ($\phi=\sigma_R=\omega=0$) the endemic equilibria can be found in closed form. Let $x=\delta i/\kappa$ be the force of infection in units of the death rate. Setting \eqref{eq:model} to zero gives $s_0=1/(1+x)$, $s_1=(1-p)x/[(1+x)(\sigma x+1+\theta)]$, and the condition $\dot i=0$ becomes
\begin{equation}\label{eq:F}
\frac{\delta}{1+x}\Big[p+(1-p)\frac{\sigma x+\theta}{\sigma x+1+\theta}\Big]=1 ,
\end{equation}
whose left side equals $R_0$ at $x=0$. Equivalently,
\begin{equation}\label{eq:quad}
\sigma x^2+(1+\theta+\sigma-\delta\sigma)\,x+(1+\theta)(1-R_0)=0 .
\end{equation}
For the core model it reduces to $x^2+(2-\delta)x+1-R_0=0$; it does not depend on $\eps$.

\begin{proposition}[Equilibria]\label{prop:eq}
Let $\phi=\sigma_R=\omega=0$. For $R_0>1$ there is exactly one endemic equilibrium. For $R_0<1$ there are two endemic equilibria (merging at $R_0=R_{\rm sn}$) if and only if
\begin{equation}\label{eq:bb}
\sigma(\delta-1)>1+\theta\qquad\text{and}\qquad R_0> R_{\rm sn}=1-\frac{(\delta\sigma-1-\theta-\sigma)^2}{4\sigma(1+\theta)},
\end{equation}
and none otherwise. The transcritical bifurcation at $R_0=1$ is backward if and only if $\sigma(\delta-1)>1+\theta$ with $\delta=(1+\theta)/[p(1+\theta)+(1-p)\theta]$; for $\theta=0$ this reads $\sigma>p/(1-p)$.
\end{proposition}

\begin{proof}
The product of the roots of \eqref{eq:quad} is $(1+\theta)(1-R_0)/\sigma$ and their sum $(\delta\sigma-1-\theta-\sigma)/\sigma$. For $R_0>1$ the product is negative and there is one positive root. For $R_0<1$ both roots are positive if and only if the sum is positive and the discriminant is non-negative, which is \eqref{eq:bb}. At $R_0=1$ one root vanishes and the other is the sum; the bifurcating branch enters $R_0<1$ when the sum is positive.
\end{proof}

\begin{figure}[t]
\centering
\includegraphics[width=\textwidth]{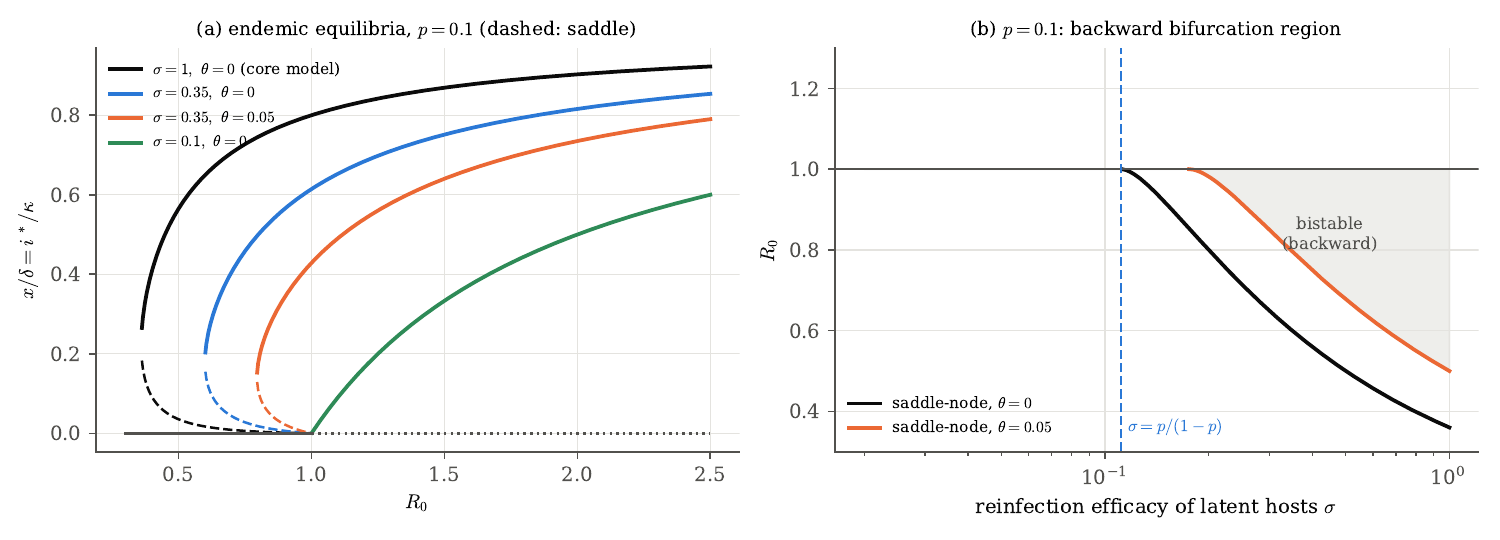}
\caption{(a) Endemic equilibria from \eqref{eq:quad} for $p=0.1$ (solid: upper branch $E_1$; dashed: saddle $E_2$). (b) Bistable (backward-bifurcation) region in the $(\sigma,R_0)$ plane for $p=0.1$, bounded below by the saddle-node $R_{\rm sn}$ of \eqref{eq:bb}. For $\theta=0$ it starts at $\sigma=p/(1-p)$.}
\label{fig:equilibria}
\end{figure}

For the core model this gives two equilibria for $4p(1-p)<R_0<1$ and a backward bifurcation for $p<1/2$, in agreement with \citet{Katriel2019}. Reactivation makes the backward bifurcation harder to obtain, both because it adds $\theta$ to the right side of \eqref{eq:bb} and because, at fixed $R_0$, it lowers $\delta$. Partial protection of latent hosts makes it harder by reducing $\sigma$. \citet{Feng2000} found that a backward bifurcation requires a sufficiently strong exogenous reinfection; condition \eqref{eq:bb} makes this requirement explicit for the present model. Figure~\ref{fig:equilibria} shows the equilibrium branches and the bistable region. With imperfect immunity ($\sigma_R>0$ or $\omega>0$) the equilibria solve a single equation in $x$ (Appendix~\ref{app:eq}); with disease-induced deaths we compute them numerically.

\section{Outbreak cycles and silent periods}\label{sec:cycles}

\begin{figure}[t]
\centering
\includegraphics[width=\textwidth]{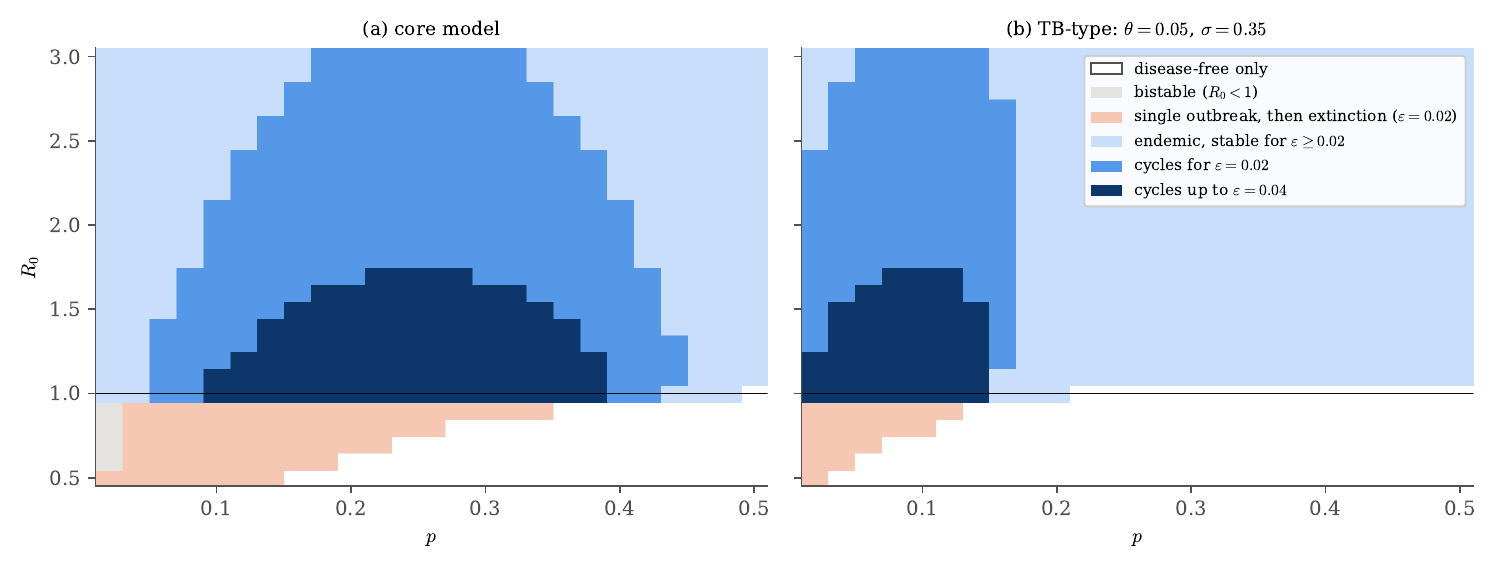}
\caption{Dynamical regimes in the $(p,R_0)$ plane. (a) core model; (b) $\theta=0.05$, $\sigma=0.35$. Outbreak cycles exist where the endemic equilibrium is unstable at the given $\eps$. Below $R_0=1$: bistability between the disease-free and the endemic state, or a single outbreak followed by extinction when $E_1$ is unstable. An exponentially thin band of cycles just below $R_0=1$ (see Section~\ref{sec:discussion}) is not resolved.}
\label{fig:regimes}
\end{figure}

The upper endemic equilibrium $E_1$ loses stability through a Hopf bifurcation when $\eps$ decreases below a critical value $\eps_c$, which depends on all the other parameters. For $\eps<\eps_c$ the model has a stable relaxation cycle: a short outbreak that infects a large fraction of the population, followed by a long silent period in which $i$ becomes very small while births rebuild the naive class. For $R_0<1$ and $E_1$ unstable, a large introduction produces a single outbreak, after which the infection dies out. Figure~\ref{fig:regimes} classifies the $(p,R_0)$ plane at $\eps=0.02$ and $\eps=0.04$ for the core model and for a tuberculosis-type parameter set ($\theta=0.05$, $\sigma=0.35$). Outbreak cycles occupy a region bounded below by $R_0=1$ and above by the Hopf ceiling; they require small $\eps$, and the ceiling decreases with $R_0$. The tuberculosis-type ingredients shrink the region towards small $p$: at $\eps=0.02$, cycles exist for $p<0.44$ in the core model but only for $p\lesssim0.16$ with $\theta=0.05$, $\sigma=0.35$.

\paragraph{The silent period in the core model.} For $\eps\to0$ the silent period obeys an entry--exit (area) rule: since $(\ln i)'=\Reff-1$, the integral of $\Reff-1$ between two outbreak peaks vanishes. The trajectory, having decayed while $\Reff<1$, must grow back while $\Reff>1$, and the next outbreak comes long after $\Reff$ has returned to 1. The inter-epidemic period satisfies $(R_0-1)\mu T=C(1-e^{-\mu T})$, so that $\mu T\simeq C(p)/(R_0-1)$ near threshold, while the trough deepens as $\ln i_{\min}\simeq-\Phi/\eps$ (Appendix~\ref{app:law}). This is the delayed loss of stability of slow--fast systems \citep{Neishtadt1987,DeMaesschalck2016}, which also governs the return of epidemics in the SIR model with slow demography \citep{Jardon2021}. This is the baseline against which we measure the effect of each ingredient. We take $p=0.1$ and $R_0=1.25$ as reference; in the core model, $\eps_c=0.036$ and, at $\eps=0.02$, $\mu T=3.56$ host lifetimes with $i_{\min}=10^{-10}$.

\begin{figure}[t]
\centering
\includegraphics[width=\textwidth]{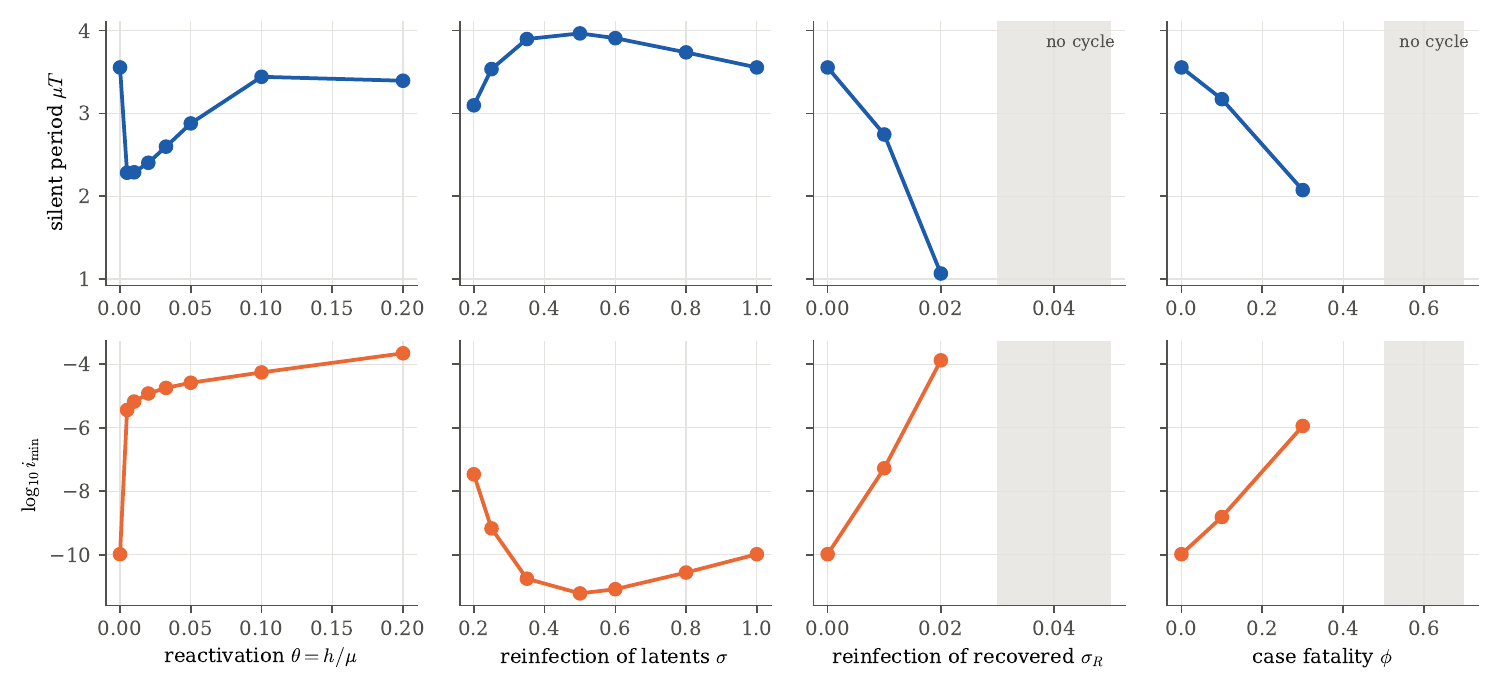}
\caption{Inter-epidemic period $\mu T$ (top) and trough $i_{\min}$ (bottom) as each ingredient is varied from the core model at fixed $p=0.1$, $R_0=1.25$, $\eps=0.02$. Grey: no sustained cycle. Disease-induced deaths are added with variable population size.}
\label{fig:sweeps}
\end{figure}

\paragraph{The Hopf boundary without reactivation.} For $\theta=\phi=\sigma_R=\omega=0$ the Hopf boundary can be computed exactly.

\begin{proposition}[Hopf boundary]\label{prop:hopf}
Let $\theta=\phi=\sigma_R=\omega=0$, $R_0>1$, and let $x>0$ be the root of \eqref{eq:quad}. The endemic equilibrium is stable for $\kappa>\kappa_c$ and unstable for $\kappa<\kappa_c$, with
\begin{equation}\label{eq:hopf}
\kappa_c=\frac{x\,\delta\,\big[\sigma(1-p)-p\big]}{(2+x+\sigma x)(1+x)(1+\sigma x)} .
\end{equation}
In particular, a Hopf bifurcation exists if and only if $\sigma(1-p)>p$.
\end{proposition}

\begin{proof}
With $N=1$ the system reduces to $(s_0,s_1,i)$. At the equilibrium, $\delta i=\kappa x$, $\delta s_0=\delta/(1+x)$ and $\delta[(1-p)s_0-\sigma s_1]=\delta(1-p)/[(1+x)(1+\sigma x)]$, so every entry of the Jacobian is either proportional to $\kappa$ or independent of it, and the coefficients of the characteristic polynomial $\lambda^3+a_1\lambda^2+a_2\lambda+a_3$ are polynomials in $\kappa$. A direct computation gives $a_1=\kappa(2+x+\sigma x)>0$, $a_3=\kappa^2x\delta\big[\frac{\sigma x+p}{1+x}-\frac{\sigma(1-p)}{1+\sigma x}\big]$, which is positive on the upper branch, and
\begin{equation*}
a_1a_2-a_3=\kappa^2\Big\{x\delta\big[p-\sigma(1-p)\big]+\kappa\,(2+x+\sigma x)(1+x)(1+\sigma x)\Big\}.
\end{equation*}
By the Routh--Hurwitz criterion the equilibrium is stable if and only if $a_1a_2>a_3$, which gives \eqref{eq:hopf}.
\end{proof}

For $\sigma=1$, \eqref{eq:hopf} gives $\kappa_c=x\delta(1-2p)/[2(1+x)^3]$, so that in the core model a Hopf bifurcation exists if and only if $p<1/2$; the formula agrees with the numerically computed ceiling to six digits for all the cases we checked. We computed the first Lyapunov coefficient $\ell_1$ along the Hopf boundary. In the core model the coefficient has a closed form.

\begin{proposition}[Criticality in the core model]\label{prop:l1}
Let $\theta=\phi=\sigma_R=\omega=0$, $\sigma=1$, and consider the Hopf point \eqref{eq:hopf}, parametrised by $x>1-2p$ and $0<p<1/2$, where $\delta=(1+x)^2/(x+p)$, $\kappa_c=x(1-2p)/[2(1+x)(x+p)]$ and the Hopf frequency (in the time $\tau$) is
\begin{equation*}
\Omega^2=\frac{x^2(1-2p)(x+2p-1)}{4(1+x)(x+p)^2}.
\end{equation*}
With the critical eigenvector normalised so that its $i$-component equals 1, the first Lyapunov coefficient is
\begin{equation}\label{eq:l1}
\ell_1=\frac{(1-4p)\,(1+x)^6}{\Omega\,x^2\,(x+p)\,(x+2p-1)\,\big[(5-8p)\,x+3(1-2p)\big]} .
\end{equation}
All factors except $1-4p$ are positive on the Hopf curve. Hence the bifurcation is subcritical for $p<1/4$ and supercritical for $p>1/4$, for every $R_0$, and $p=1/4$ is a line of degenerate Hopf points (generalised Hopf or Bautin points, provided the second Lyapunov coefficient does not vanish there, which we have not checked).
\end{proposition}

\begin{proof}
In the parametrisation by $(x,p)$ every entry of the Jacobian, of the quadratic part of the vector field and of the critical eigenvectors is a rational function of $x$ and $p$, except for the single irrational quantity $\Omega$, which enters only through $(\mathrm{i}\Omega)^2=-\Omega^2$. The formula for $\ell_1$ \citep{Kuznetsov2004} can therefore be evaluated symbolically, without any numerical approximation. After clearing denominators (Appendix~\ref{app:l1}), \eqref{eq:l1} becomes an identity between two polynomials in $x$ and $p$ with integer coefficients, of total degree 68 and 584 terms each, which we verified by expanding both sides. The positivity of the remaining factors follows from $x>0$, $p<1/2$ and $x+2p-1>0$, the last being the condition $\Omega^2>0$.
\end{proof} For $\sigma<1$ there is no such universal value: numerically, the transition point $p^*$ depends on $R_0$: for $\sigma=0.35$ it is $p^*=0.16$ at $R_0=1.2$ and $0.19$ at $R_0=2$, and reactivation lowers it ($p^*=0.08$--$0.12$ for $\sigma=0.35$, $\theta=0.05$). Tuberculosis-like parameters ($p\approx0.05$) are therefore on the subcritical side. The criticality depends on the bifurcation parameter and on the other ingredients of the model. In a related two-stage model with spontaneous activation and waning immunity, studied in mean field and on networks \citep{MunozNetworks2026}, the oscillations appear through a supercritical Hopf bifurcation as the spontaneous activation rate is decreased, although $p=0.15<1/4$ there. This does not contradict Proposition~\ref{prop:l1}, which concerns the core model without any source of infection and with $\eps$ as bifurcation parameter; a source of infection lowers the transition point $p^*$, as reactivation does here.

\paragraph{From the Hopf point to relaxation oscillations.} Hopf theory is local, while the outbreaks and silences we study are large relaxation cycles. To check that they belong to the same family, we continued the stable cycle numerically in $\eps$, from far below $\eps_c$ up to its disappearance, using the final state at each $\eps$ as the initial condition for the next (Fig.~\ref{fig:branches}). In every case a single branch of stable cycles connects the relaxation oscillations at small $\eps$ with the Hopf point. In the subcritical case the stable branch ends at a fold of cycles slightly above $\eps_c$ (0.9\% above for the core model with $p=0.1$, $R_0=1.25$, and 6.5\% above for the tuberculosis parameters of Section~\ref{sec:tb}), where it meets the unstable cycles born at the Hopf point; between $\eps_c$ and the fold, the cycle coexists with the stable endemic state. In the supercritical case ($p=0.35$) the amplitude decreases to zero at $\eps_c$. Integrations from random initial conditions at $\eps=\eps_c/2$ converge to the same cycle in all cases, and in these tests we found no other attractor with $i>0$. The branches also display the effect of reactivation (Section~\ref{sec:reactivation}): without reactivation the amplitude $\ln(i_{\max}/i_{\min})$ grows like $1/\eps$, as the entry--exit law predicts, while with reactivation it saturates. We therefore use $\eps_c$ as the boundary of outbreak cycles, with an error of at most a few percent in the subcritical case.

\begin{figure}[t]
\centering
\includegraphics[width=\textwidth]{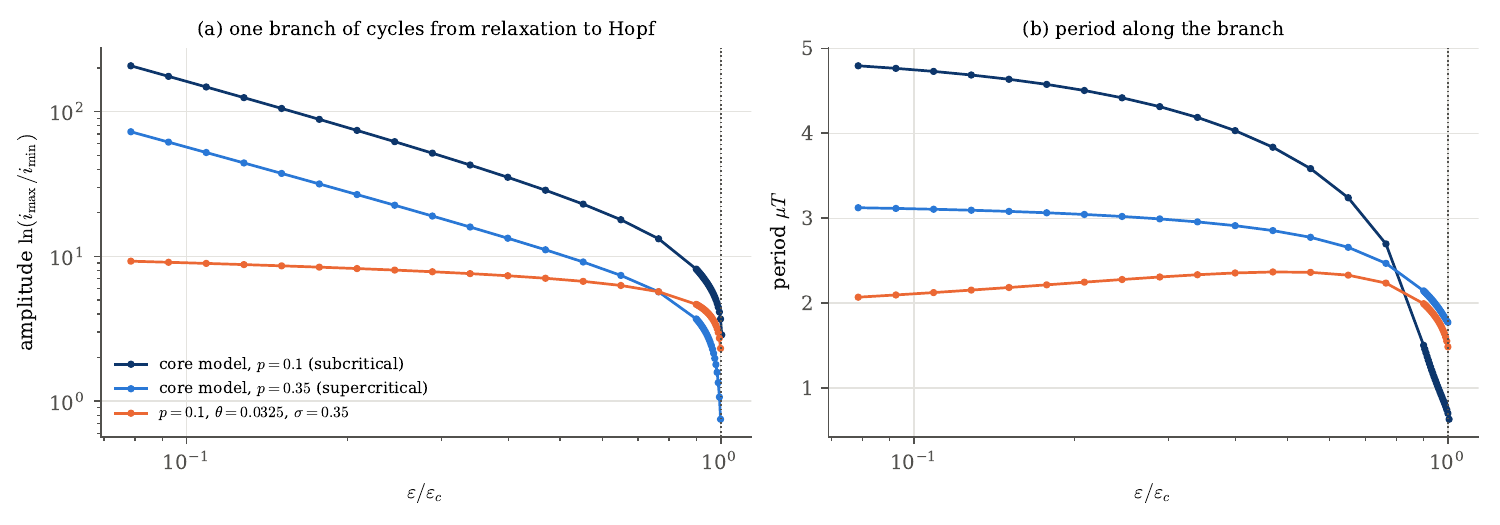}
\caption{Continuation of the stable cycle in $\eps$ ($R_0=1.25$). (a) Amplitude and (b) period $\mu T$ against $\eps/\eps_c$. A single branch joins the relaxation oscillations at small $\eps$ to the Hopf point: through a small fold of cycles in the subcritical case ($p=0.1$), continuously in the supercritical case ($p=0.35$). With reactivation (orange) the amplitude saturates instead of growing like $1/\eps$.}
\label{fig:branches}
\end{figure}

\begin{figure}[t]
\centering
\includegraphics[width=\textwidth]{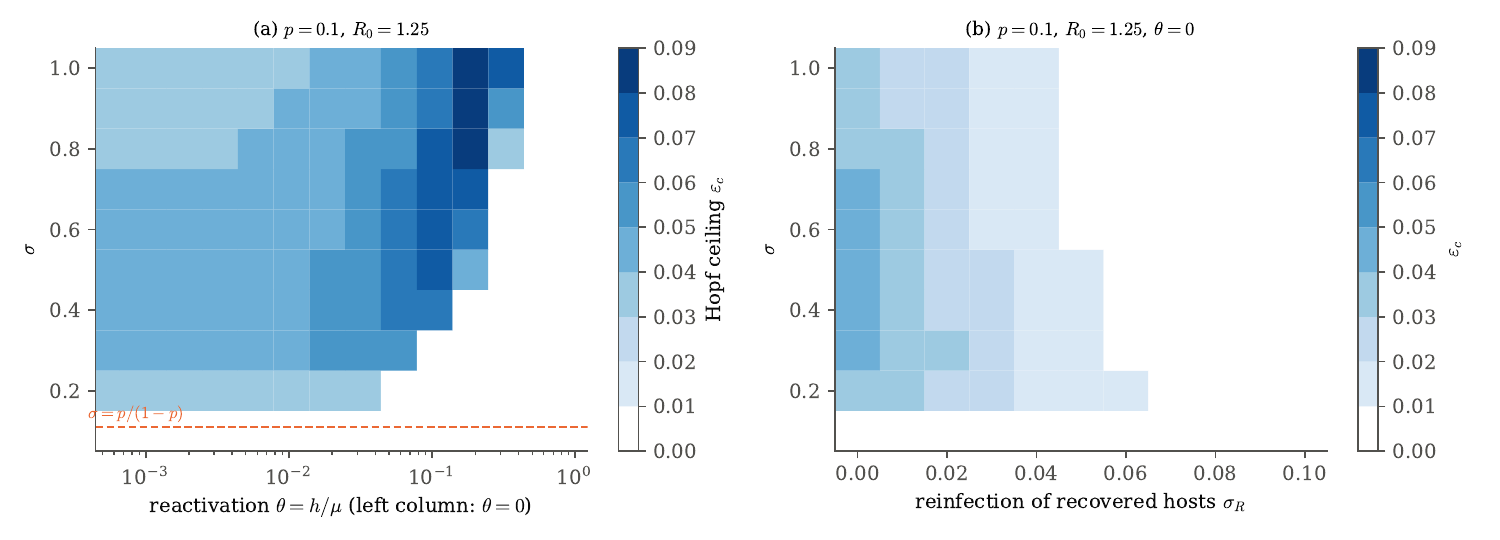}
\caption{Hopf ceiling $\eps_c$ (white: no Hopf bifurcation, no cycles) at $p=0.1$, $R_0=1.25$. (a) Against reactivation $\theta$ and reinfection efficacy of latent hosts $\sigma$; the dashed line is the threshold $\sigma=p/(1-p)$ for $\theta=0$. (b) Against $\sigma$ and the reinfection efficacy of recovered hosts $\sigma_R$, for $\theta=0$.}
\label{fig:maps}
\end{figure}

Figure~\ref{fig:sweeps} shows how each ingredient changes the cycle at this reference, and Fig.~\ref{fig:maps} how the Hopf ceiling depends on pairs of them. The three results below explain these figures.

\section{Reactivation eliminates the entry--exit mechanism}\label{sec:reactivation}

Reactivation moves latent hosts to the infectious class at a rate that does not depend on $i$. In \eqref{eq:logi} it adds the term $\kappa\theta s_1/i$, negligible during an outbreak and dominant during the silence. While $\Reff<1$, $i$ cannot fall below the level at which reactivation balances the loss,
\begin{equation}\label{eq:floor}
i\;\gtrsim\;i_f=\frac{\kappa\theta\,s_1}{1-\Reff}\qquad(\Reff<1),
\end{equation}
which is algebraic in $\eps$ rather than exponentially small. Reactivation therefore acts as a source of infection internal to the population. Its effect is similar to that of an external source \citep{MeacciSilence}, but it acts only on latent hosts, and its strength is proportional to the latent pool created by the epidemic itself.

\begin{figure}[t]
\centering
\includegraphics[width=\textwidth]{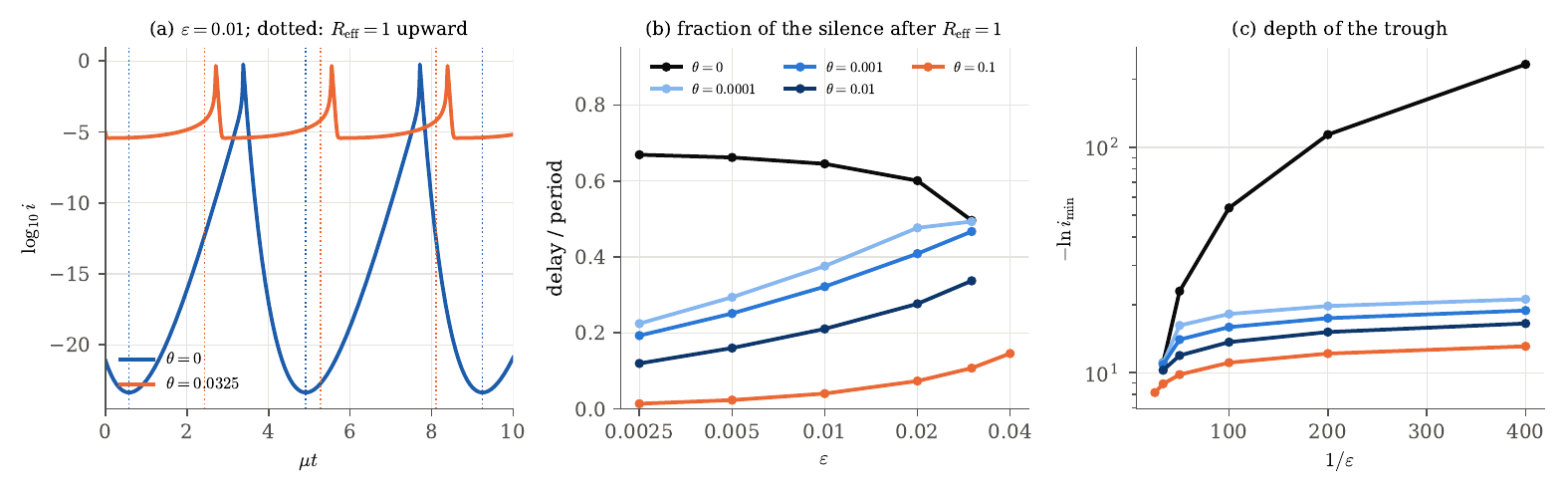}
\caption{Reactivation eliminates the entry--exit mechanism ($p=0.1$, $R_0=1.25$). (a) Time series at $\eps=0.01$ without reactivation and with $\theta=0.0325$; dotted lines mark the upward crossings of $\Reff=1$. (b) Fraction of the period that elapses between the crossing and the next peak. (c) Depth of the trough against $1/\eps$ (log scale): linear growth without reactivation, logarithmic with it.}
\label{fig:reactivation}
\end{figure}

The consequence is that the silence is no longer an entry--exit phenomenon. The trajectory no longer needs to pay back, while $\Reff>1$, the decay accumulated while $\Reff<1$; it only needs to grow from $i_f$ to the outbreak level. If $\Reff-1\simeq a\,\mu(t-t^*)$ after the upward crossing at $t^*$, this takes
\begin{equation}\label{eq:delay}
\mu\,(t_{\rm peak}-t^*)\simeq\Big(\frac{2\kappa\ln(1/i_f)}{a}\Big)^{1/2},
\end{equation}
which vanishes as $\eps\to0$ up to a logarithmic factor. The silence is then set by the time $t^*$ that $\Reff$ needs to return to 1, as in a threshold model, and not by the area rule. Figure~\ref{fig:reactivation} confirms this over $10^{-4}\le\theta\le0.1$ and $0.0025\le\eps\le0.04$. In the core model about two thirds of the period elapse after $\Reff$ has returned to 1, and this fraction stays finite as $\eps\to0$. With reactivation the fraction decreases with $\eps$, as $\eps^{1/2}$ up to logarithmic factors (fitted exponents between $0.45$ and $0.7$), and the trough depth $-\ln i_{\min}$ grows only logarithmically in $1/\eps$: at $\eps=0.0025$ it is $233$ without reactivation and between $13$ and $21$ for $\theta$ between $0.1$ and $10^{-4}$.

\begin{observation}
Any positive reactivation rate eventually dominates. Comparing the floor \eqref{eq:floor} with the trough of the core model, $i_{\max}e^{-\Phi/\eps}$, reactivation controls the silence when $\theta\gtrsim\theta_\times\sim e^{-\Phi/\eps}/(\eps\,s_1)$, where $s_1$ is the latent fraction during the silence; this threshold is exponentially small in $1/\eps$.
\end{observation}

In our computations, $\theta=10^{-4}$ (a lifetime reactivation probability of $0.01\%$) already shortens the silence from $3.56$ to $2.71$ host lifetimes and raises the trough from $10^{-10}$ to $9\times10^{-8}$ at $\eps=0.02$; at $\eps=0.03$, where the trough of the core model is only $1.6\times10^{-5}$, values up to $\theta=10^{-3}$ have little effect. Reactivation also changes how the silence ends. At fixed $R_0$, a larger $\theta$ shifts part of $R_0$ from the primary route to the reactivation route, so that $\delta p$ decreases ($0.97$ for $\theta=0.0325$ and $0.69$ for $\theta=0.1$ at $R_0=1.25$). When $\delta p<1$, renewal of the naive class alone cannot bring $\Reff$ above 1: the next outbreak needs the latent pool to be rebuilt by the low-level transmission that reactivation maintains during the silence. The silence then lengthens again with $\theta$ (Fig.~\ref{fig:sweeps}). Reactivation also has a subtler effect at extremely small $\eps$. At the endemic equilibrium the reactivation term $\kappa\theta s_1/i$ in \eqref{eq:logi} is of order $\theta$, independently of $\eps$, and for $\eps\ll\theta$ it damps the oscillatory mode. For $p=0.1$, $R_0=1.25$ the endemic state restabilises at a second Hopf point $\eps_L\approx2\times10^{-7}$, $5\times10^{-7}$ and $2\times10^{-6}$ for $\theta=10^{-3}$, $3\times10^{-3}$ and $10^{-2}$; for $\theta=0.1$ there is no such point. These values correspond to diseases lasting minutes to hours over a host lifetime, and they do not affect the results above. Small reactivation raises the Hopf ceiling, up to about twice its value in the core model near $\theta\approx0.2$ (Fig.~\ref{fig:maps}a), but very strong reactivation ($\theta\gtrsim0.5$ at $R_0=1.25$) stabilises the endemic state: when most of $R_0$ comes from reactivation, transmission no longer depends on the build-up of latent hosts that drives the outbreaks.

\section{Reinfection of recovered hosts destroys the oscillations}\label{sec:recovered}

Reinfection of recovered hosts has the largest effect of all the ingredients (Fig.~\ref{fig:sweeps}, Fig.~\ref{fig:maps}b). At the reference with $\eps=0.02$, the silent period falls from $3.56$ to $2.74$ host lifetimes for $\sigma_R=0.01$ and to $1.07$ for $\sigma_R=0.02$, and the cycle disappears for $\sigma_R=0.03$. The Hopf ceiling decreases steeply with $\sigma_R$ and vanishes at a critical value $\sigma_{R,c}$ beyond which there are no cycles for any $\eps$.

\begin{proposition}[Self-sustained reinfection]\label{prop:fast}
Consider the fast subsystem of \eqref{eq:model}, obtained by setting $\mu=h=\omega=0$ (no births, deaths, reactivation or waning), with $\phi=0$. It has an endemic equilibrium with $s_0=0$,
\begin{equation*}
r=\frac{1}{\sigma_R\delta},\qquad s_1=\frac{1-p}{\sigma\delta},\qquad i=1-r-s_1,
\end{equation*}
if and only if
\begin{equation}\label{eq:sRc}
\delta>\frac{1}{\sigma_R}+\frac{1-p}{\sigma},\qquad\text{equivalently}\qquad \sigma_R>\sigma_{R,c}=\frac{1}{\delta-(1-p)/\sigma}.
\end{equation}
\end{proposition}

\begin{proof}
With $\mu=h=\omega=\phi=0$ the naive class only decreases, and an equilibrium with $i>0$ has $s_0=0$. Then $\dot r=0$ gives $\sigma_R\delta r=1$, $\dot i=0$ gives $\delta(\sigma s_1+p\sigma_R r)=1$, hence $\sigma\delta s_1=1-p$, and $\dot s_1=0$ is then satisfied. The equilibrium is admissible if and only if $r+s_1<1$, which is \eqref{eq:sRc}.
\end{proof}

\begin{figure}[t]
\centering
\includegraphics[width=\textwidth]{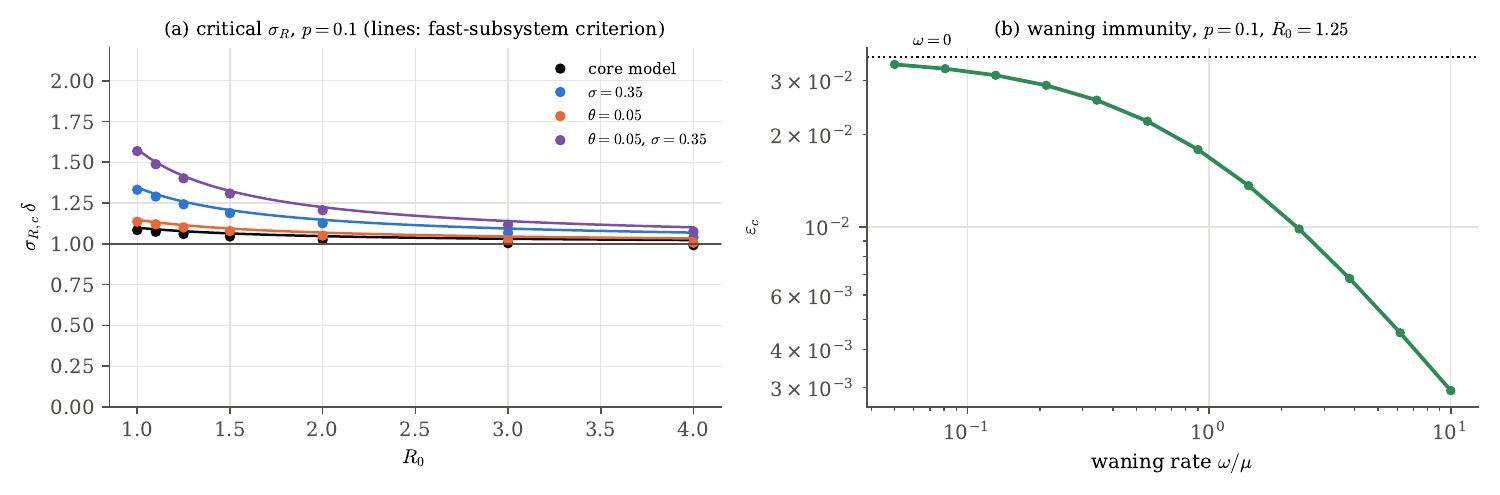}
\caption{Imperfect immunity after recovery ($p=0.1$). (a) Critical reinfection efficacy of recovered hosts, scaled by the number of infections per case, against $R_0$: above $\sigma_{R,c}$ there are no cycles for any $\eps$. Symbols: bisection on the existence of a Hopf bifurcation; lines: criterion \eqref{eq:sRc}. (b) Hopf ceiling against the waning rate of immunity, $R_0=1.25$; it follows $\eps_c(0)/(1+\omega/\mu)$.}
\label{fig:immunity}
\end{figure}

When \eqref{eq:sRc} holds, the loop recovered $\to$ latent $\to$ infectious $\to$ recovered sustains transmission on the time scale of the disease, without births. The endemic prevalence is then of order one instead of order $\eps$, the slow--fast structure that produces outbreaks and silences is lost, and we find the endemic state to be stable. Below the threshold the endemic prevalence is $O(\eps)$ and the oscillatory instability persists, with a Hopf ceiling that decreases to zero as $\sigma_R\to\sigma_{R,c}$. The fast-subsystem criterion predicts the numerically computed $\sigma_{R,c}$ to within 4\% for $1\le R_0\le4$, with and without reactivation and partial protection of latent hosts (Fig.~\ref{fig:immunity}a). Since $\delta$ is large, $\sigma_{R,c}\approx1/\delta$: one case must reinfect fewer than about one recovered host per infectious period when the population is mostly recovered.

The mechanism is the following. After an outbreak most hosts are recovered, and it is the slow replacement of recovered hosts by births that keeps $\Reff$ below 1 and makes the silence long. If recovered hosts can be reinfected, the epidemic converts them into latent hosts, which are fully activatable, and into new cases. When $\sigma_R\delta$ is of order one, this leak acts on the time scale of the disease rather than of the host lifetime, the refractory reservoir disappears, and the population settles to a stable endemic state. This is why the critical value depends on the number of infections per case and on the protection of latent hosts, which control the fast loop, and not on $\eps$, $\theta$ or $\omega$, which are slow.

Waning immunity ($\omega>0$) acts in the same direction but more gently, because it is not amplified by the epidemic. Its effect is well described by replacing the host lifetime by the duration of immunity in the refractory period: $\eps_c(\omega)\simeq\eps_c(0)/(1+\omega/\mu)$, to within 10\% for $0\le\omega/\mu\le10$ (Fig.~\ref{fig:immunity}b). Cycles persist with waning immunity as long as $(\mu+\omega)/\gamma<\eps_c(0)$.

\paragraph{Disease-induced mortality.} We model deaths from disease with variable population size: births stay at the rate $\Lambda=\mu$ and a fraction $\phi$ of those leaving the infectious class die. Deaths remove hosts that would otherwise join the refractory class, and after a large outbreak the surviving population is smaller, so that the fraction of naive hosts recovers faster. Both effects shorten the silent period ($\mu T=3.17$ for $\phi=0.1$ and $2.07$ for $\phi=0.3$ at $\eps=0.02$) and lower the Hopf ceiling by a factor of about three for $\phi=0.7$. Mortality thus weakens the refractory reservoir in the same way as imperfect immunity, but it does not remove the cycles for small enough $\eps$.

\section{Partial protection of latent hosts has a small effect}\label{sec:latent}

Partial protection of latent hosts, the natural-history feature that tuberculosis models usually emphasise \citep{VynnyckyFine1997,Andrews2012}, changes the cycles comparatively little. At fixed $R_0$ the silent period lengthens slightly ($\mu T=3.97$ at $\sigma=0.5$ against $3.56$ at $\sigma=1$), the trough deepens, and the Hopf ceiling changes by at most 25\% for $0.2\le\sigma\le1$ (Fig.~\ref{fig:maps}a). Cycles disappear only when $\sigma$ falls below a threshold that is small for small $p$.

By Proposition~\ref{prop:hopf}, for $\theta=0$ outbreak cycles exist for small enough $\eps$ if and only if
\begin{equation}\label{eq:sigmamin}
\sigma(1-p)>p ,
\end{equation}
independently of $R_0>1$; the bisection thresholds agree with $p/(1-p)$ to four significant figures.

Condition \eqref{eq:sigmamin} has a simple reading: the latent route, weighted by its reinfection efficacy, must be more likely than the primary route. For $\sigma=1$ it reduces to the condition $p<1/2$ for the existence of Hopf bifurcations in the core model. By Proposition~\ref{prop:eq} it is also exactly the condition for the bifurcation at $R_0=1$ to be backward when $\theta=0$: oscillations and backward bifurcation both require that reinfection of latent hosts be strong enough to drive transmission. With reactivation the threshold increases (for example $\sigma_{\min}=0.20$ instead of $0.11$ for $p=0.1$, $R_0=1.5$, $\theta=0.05$), but it remains well below the values $\sigma\approx0.2$--$0.5$ estimated for tuberculosis \citep{Andrews2012,VynnyckyFine1997} when $p$ is about $0.05$. Partial protection of latent hosts is therefore not an obstacle to outbreak cycles in a tuberculosis-type infection; imperfect immunity after recovery is.

\section{Finite populations and the depth of the silence}\label{sec:finite}

The deterministic silences are extremely deep, and this makes the core model fragile in finite populations. In a population of $N$ hosts the infectious class cannot fall below one host, so a silence whose deterministic trough satisfies $N i_{\min}\ll1$ ends with extinction rather than with a new outbreak. At the reference parameters ($p=0.1$, $R_0=1.25$, $\eps=0.02$) the core model has $i_{\min}=10^{-10}$, so recurrent outbreaks would require populations of order $10^{10}$ or more, and since $\ln i_{\min}\propto-1/\eps$ the required size grows exponentially as the disease becomes shorter. The outbreak cycles, the law of silence and the entry--exit structure of the core model are therefore properties of the deterministic limit that a finite population cannot display. Reactivation changes this. Because it keeps the trough at an algebraic level (Section~\ref{sec:reactivation}), the required size is moderate: $i_{\min}=1.8\times10^{-5}$ for $\theta=0.0325$, so populations of order $10^5$ suffice. Moreover, an infection that disappears from the infectious class can return from the latent pool, so extinction requires the latent class to be empty as well.

\begin{figure}[t]
\centering
\includegraphics[width=\textwidth]{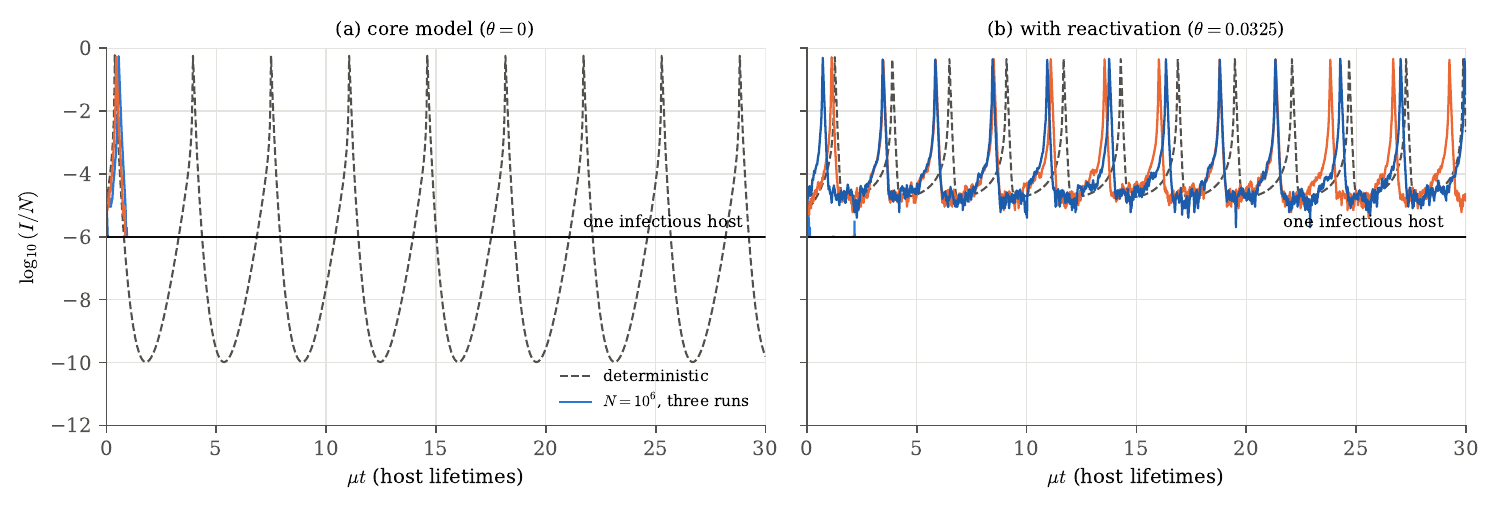}
\caption{Finite populations ($N=10^6$; $p=0.1$, $R_0=1.25$, $\eps=0.02$). Three stochastic runs (solid) and the deterministic solution (dashed), starting from a small introduction into a naive population. The horizontal line marks one infectious host. (a) Core model: the deterministic trough lies four orders of magnitude below one host, and the infection goes extinct in the first silence. (b) With reactivation, the trough stays above one host and the outbreaks recur.}
\label{fig:finite}
\end{figure}

We checked this with a stochastic version of the model (binomial tau-leaping with constant population; Fig.~\ref{fig:finite}). Without reactivation, all runs with $N$ between $10^4$ and $10^7$ went extinct during the first silence, after at most one outbreak. With $\theta=0.0325$ the infection went extinct in all runs with $N=10^4$, but for $N=10^5$--$10^7$ it persisted for 30 host lifetimes in 75--95\% of the runs, with about ten outbreaks whose timing follows the deterministic cycle; the extinctions that did occur were early fade-outs of the initial introduction. The depth of the trough, which is a curiosity in the deterministic model, is thus what decides whether the outbreak cycles can be observed at all.

The same fragility motivated earlier work on two-stage contagion. A small external source of infection ends the silence of finite populations \citep{MeacciSilence}, and in network implementations a rate of spontaneous activation plays the same role \citep{MunozNetworks2026}; that rate is denoted $\sigma$ there and should not be confused with the reinfection efficacy $\sigma$ used here. Endogenous reactivation provides this source within the natural history of the infection. Its strength is proportional to the latent pool, so it does not have to be added as an external ingredient. For tuberculosis-like values the troughs are shallow (Section~\ref{sec:tb}), and the deterministic predictions should carry over to populations of moderate size.

\section{Illustration with tuberculosis-like parameter values}\label{sec:tb}

\begin{table}[t]
\centering
\small
\begin{tabular}{lllp{5.6cm}}
\toprule
Quantity & Value & Range & Source / remark\\
\midrule
Host lifetime $1/\mu$ & 65 yr & 55--75 yr & demographic\\
Duration of active disease $1/\gamma$ & 2 yr & 1.5--3 yr & untreated disease \citep{Styblo1985,Tiemersma2011,Ragonnet2021}\\
$\eps=\mu/\gamma$ & 0.03 & 0.02--0.05 & \\
Infections per case $\delta$ & 20 & 8--30 & $\approx10$ per case-year \citep{Styblo1985,vanLeth2008,Dye2008}\\
Primary progression $p$ & 0.05 & 0.03--0.14 & \citep{VynnyckyFine1997,Blower1995}\\
Reactivation $\theta=h/\mu$ & 0.05 & 0.01--0.07 & lifetime risk 1--7\%, $h\approx5\times10^{-4}$ yr$^{-1}$ \citep{VynnyckyFine1997,Blower1995}\\
Reinfection of latent hosts $\sigma$ & 0.35 & 0.21--0.5 & 79\% protection \citep{Andrews2012}; \citep{VynnyckyFine1997}\\
Reinfection of recovered hosts $\sigma_R$ & --- & $\gtrsim\sigma$ & higher than new infection after treatment \citep{Verver2005,Gomes2012}\\
Case fatality $\phi$ & 0.5 & 0.5--0.7 & untreated disease \citep{Styblo1985,Tiemersma2011}\\
\midrule
$R_0$ from \eqref{eq:R0} & 1.9 & & with the central values\\
\bottomrule
\end{tabular}
\caption{Parameter values for untreated tuberculosis.}
\label{tab:tb}
\end{table}

Table~\ref{tab:tb} lists values for untreated tuberculosis. Styblo's rule, that a smear-positive case infects about ten people per year for about two years \citep{Styblo1985}, gives $\delta\approx20$; with $p=0.05$ and a lifetime reactivation risk of about 5\%, \eqref{eq:R0} gives $R_0\approx1.9$, about half of it from reactivation. Styblo's rule has been questioned for recent data \citep{vanLeth2008,Dye2008}, and we use it only for orders of magnitude. These values satisfy \eqref{eq:sigmamin} comfortably, so protection of latent hosts is not limiting. With $\sigma=0.35$, $\phi=0.5$ and $\sigma_R=0$ the Hopf ceiling is $\eps_c=0.018$. It changes little with $\sigma$ ($0.019$ for $\sigma=0.21$, $0.016$ for $\sigma=0.5$), is $0.033$ without disease-induced deaths, falls to $0.004$ for $\sigma_R=0.02$, and there is no Hopf bifurcation at all for $\sigma_R\ge0.05$, in line with \eqref{eq:sRc}, which gives $\sigma_{R,c}=0.06$. The typical $\eps\approx0.03$ lies just above the ceiling, and only if recovered hosts are almost fully protected.

\begin{figure}[t]
\centering
\includegraphics[width=0.85\textwidth]{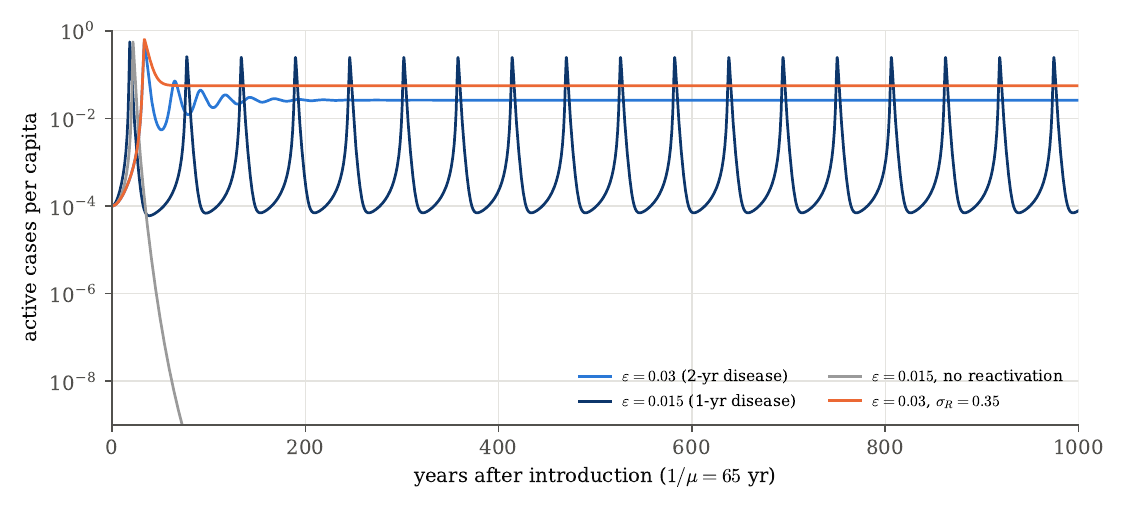}
\caption{Introduction into a naive population with the values of Table~\ref{tab:tb} ($\delta=20$, $p=0.05$, $\theta=0.05$, $\sigma=0.35$, $\phi=0.5$, $\sigma_R=0$ unless indicated), with time in years for $1/\mu=65$ yr. Cases are per capita of the initial population.}
\label{fig:ts}
\end{figure}

Figure~\ref{fig:ts} shows what this means. An introduction into a naive population produces a large outbreak, followed by a silent period of about thirty years and a second, smaller outbreak; the oscillations are damped and the endemic state is reached within about two centuries. If the disease lasts one year ($\eps=0.015$, below the ceiling) the outbreaks recur indefinitely, with a period of about 56 years and troughs at $7\times10^{-5}$ cases per capita; consistently with Section~\ref{sec:reactivation}, the troughs are shallow. Without reactivation and with the same $\delta$, $R_0=\delta p=1$, and the first outbreak is followed by extinction. With $\sigma_R=0.35$ there are no oscillations.

The model is a caricature of tuberculosis, and its outbreaks are too large: the first reaches more than half of the population, and with $\phi=0.5$ the endemic population falls to about 57\% of its initial size. Age structure, the distinction between recent and remote latent infection, and heterogeneity in susceptibility or contacts, all absent here, reduce the amplitude of outbreaks \citep{VynnyckyFine1997,Gomes2012,Cohen2007}. The qualitative conclusions are robust across the ranges of Table~\ref{tab:tb}: tuberculosis lies near the Hopf boundary, below it if the disease is short and above it if it is long; reactivation makes the silences shallow; and any appreciable reinfection of recovered hosts removes the cycles.

\subsection{Treatment}\label{sec:treatment}

\begin{figure}[t]
\centering
\includegraphics[width=\textwidth]{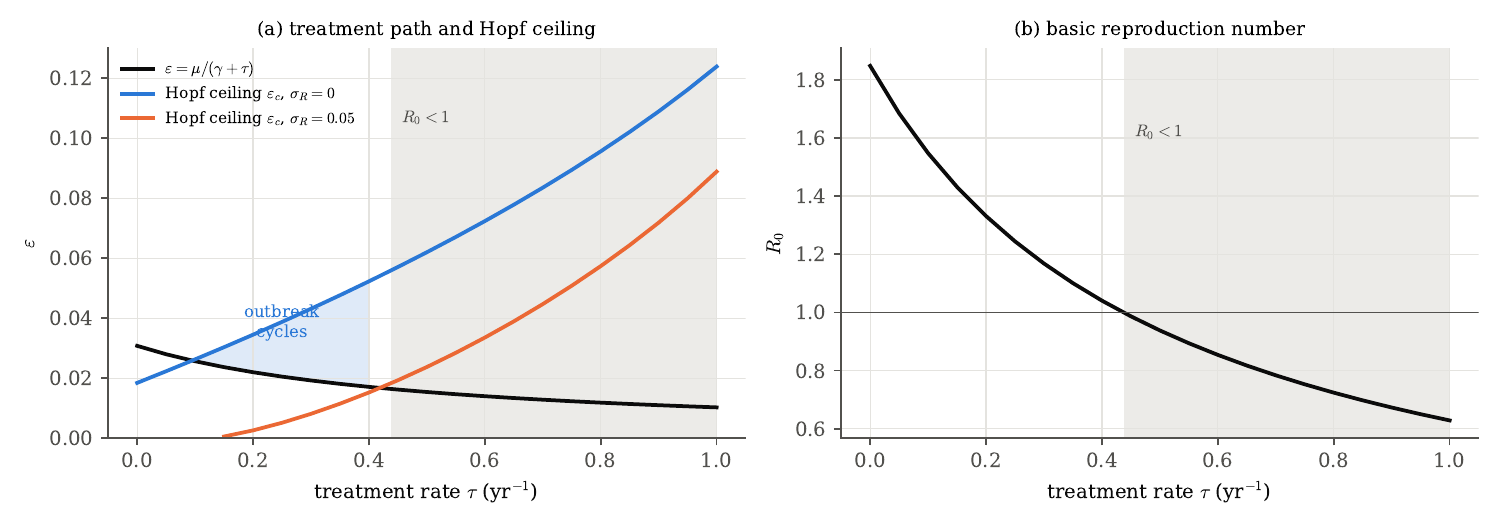}
\caption{Treatment as a path in parameter space ($\beta=10$ yr$^{-1}$, $\gamma=0.5$ yr$^{-1}$, $1/\mu=65$ yr, $p=0.05$, $\theta=0.05$, $\sigma=0.35$, $\phi=0.5$ without treatment). (a) $\eps$ (black) and the Hopf ceiling for fully protected cured patients ($\sigma_R=0$) and for $\sigma_R=0.05$. Outbreak cycles exist where $\eps<\eps_c$ and $R_0>1$ (shaded blue). (b) $R_0$ along the path. Grey: $R_0<1$, where the unstable endemic equilibrium leads to extinction after a final outbreak.}
\label{fig:treatment}
\end{figure}

Treating cases at rate $\tau$ shortens the infectious period from $1/\gamma$ to $1/(\gamma+\tau)$ and, if cured patients survive, reduces the case fatality to $\phi\gamma/(\gamma+\tau)$. In the model, treatment is therefore not a new mechanism but a path in parameter space along which $\eps=\mu/(\gamma+\tau)$, $\delta=\beta/(\gamma+\tau+\mu)$ and $\phi$ all decrease. Figure~\ref{fig:treatment} follows this path with $\beta=10$ yr$^{-1}$, $\gamma=0.5$ yr$^{-1}$ and the other values of Table~\ref{tab:tb}.

Treatment moves the system towards oscillations for three reasons, each of which follows from the previous sections. First, it reduces $\eps$: a shorter disease increases the separation between the time scale of outbreaks and that of demographic renewal, which is what produces relaxation oscillations. Second, it lowers $R_0$ towards 1, where the Hopf ceiling is highest (Fig.~\ref{fig:regimes}). Third, it lowers the case fatality, which raises the ceiling (Section~\ref{sec:recovered}). The ceiling therefore rises while $\eps$ falls. Without treatment $\eps=0.031>\eps_c=0.018$ and the endemic state is stable, with damped oscillations of period about 26 years. The two curves cross at $\tau\approx0.1$ yr$^{-1}$; between $\tau\approx0.1$ and $0.44$ yr$^{-1}$, where $R_0$ falls from $1.55$ to 1, partial treatment turns the stable endemic state into recurrent outbreaks separated by long silences. For larger $\tau$, $R_0<1$; the endemic equilibrium still exists because of the backward bifurcation, but it is unstable, and in the deterministic model the infection dies out after a final outbreak.

All this assumes that cured patients are fully protected. Treatment also lowers $\delta$, which raises the critical value $\sigma_{R,c}$ of criterion \eqref{eq:sRc}, but not enough to tolerate realistic reinfection: with $\sigma_R=0.05$ the ceiling stays below $\eps$ as long as $R_0>1$ (Fig.~\ref{fig:treatment}a), and treatment simply lowers a stable endemic level until $R_0$ falls below 1. Since treated patients appear to be at higher, not lower, risk of reinfection disease \citep{Verver2005}, this second scenario is the more plausible. The comparison shows that the protection of cured patients decides whether partial control leads to recurrent outbreaks.

\section{Discussion}\label{sec:discussion}

In biological terms, the results can be summarised as follows. When most infections stay latent until a second exposure and the disease is short compared with a lifetime, an infection can return as large outbreaks separated by decades of near absence. How long and how deep these silences are depends on whether latent infections can reactivate on their own: without reactivation the infection almost disappears between outbreaks, so that in any real population it would simply die out, while even rare reactivation keeps it at low but non-negligible levels and allows it to return. Whether outbreaks recur at all depends mainly on how well people who have recovered are protected against reinfection; the protection of latently infected people matters much less. For tuberculosis-like values the model predicts a large first outbreak in a naive population followed by damped waves, and partial treatment could bring recurrent outbreaks only if cured patients were well protected.

The main contribution of the paper is dynamical. To our knowledge, the long silent intervals of contagion models with latency and reinfection had not been explained analytically; we have shown that in the core model they are an entry--exit phenomenon, and that the closed-form Hopf boundary and the exact change of criticality at $p=1/4$ organise the outbreak cycles. We have also shown that the depth of the silence, a curiosity of the deterministic model, decides whether the cycles can be observed in a finite population. The results separate three dynamical mechanisms. In the core model, nothing feeds the infectious class during the silence and the recovered class is perfectly refractory, so the silence is an entry--exit phenomenon, long and exponentially deep. Reactivation feeds the infectious class from the latent pool and replaces this mechanism by a floor and a threshold; reinfection of recovered hosts, once self-sustaining, removes the slow--fast structure. The existence of outbreak cycles, the Hopf boundary and the backward bifurcation survive with modified thresholds, so the core model is the skeleton of the full model, and its most striking feature, the extremely deep silence, is the one that does not survive. The same mechanisms apply to other contagion processes in which a first exposure leaves a latent state that a second exposure can activate. In social contagion, where models of this type have also been proposed \citep{Katriel2019,Centola2007,Dodds2004}, spontaneous adoption by already exposed individuals plays the role of reactivation and ends the deep silences between waves of adoption, and recurrent waves require that former adopters are not easily recaptured.

For tuberculosis, the model predicts damped rather than sustained waves: a large first outbreak in a naive population, a silent period of a few decades and a slow approach to the endemic state. This agrees with the finding of \citet{Blower1995} that tuberculosis epidemics rise and fall over one or several centuries, and our analysis places untreated tuberculosis close to the Hopf boundary, where the endemic state is weakly stable and transients are long. The epidemics in naive populations of the Canadian plains illustrate the first outbreak: on the Qu'Appelle reserves the tuberculosis death rate peaked in 1886 at about 9\% per year, declined after 1890, and the disease had become endemic by the early 1930s \citep{Ferguson1955}. Contemporary observers attributed the decline to acquired resistance; in the model a similar sequence follows from depletion of the naive class and slow renewal. We do not claim a quantitative fit. For control, besides the effect of treatment discussed in Section~\ref{sec:tb}, preventive therapy of latent infection reduces $\theta$; as shown in Section~\ref{sec:reactivation}, deep entry--exit silences return only if reactivation becomes rarer than the exponentially small threshold $\theta_\times$.

The analysis has limitations. With reactivation, disease-induced deaths or imperfect immunity the Hopf boundary is computed numerically, and criterion \eqref{eq:sRc} is exact only in the singular limit. In the core model we also found an exponentially thin band of recurrent outbreaks just below $R_0=1$, bounded by a homoclinic orbit to the saddle $E_2$, which we have not studied further. The model has no age structure, heterogeneity or explicit treatment compartment. Finally, the analysis is deterministic. Section~\ref{sec:finite} shows that this matters most for the core model, whose troughs are too deep for any realistic population, and much less once reactivation is included; a systematic study of stochastic extinction and of the variability of inter-epidemic periods is left for future work.

\section{Conclusions}\label{sec:conclusions}

A minimal tuberculosis-inspired contagion model with primary progression, latent infection, exogenous reinfection and demographic renewal has a core limit, without reactivation and with lifelong immunity, and produces outbreaks separated by silent periods when the disease is short compared with the host lifetime. Its endemic equilibria solve a quadratic equation, with a backward bifurcation if and only if $\sigma(\delta-1)>1+\theta$. Of the features that distinguish tuberculosis, endogenous reactivation eliminates the entry--exit mechanism of the silence, making the trough only logarithmically deep in $1/\eps$ and the outbreak cycles robust in finite populations, where the deep troughs of the core model lead to extinction; reinfection of recovered hosts destroys the oscillations once $\delta>1/\sigma_R+(1-p)/\sigma$, when reinfection alone sustains transmission without births, while waning immunity only rescales the Hopf ceiling by $1/(1+\omega/\mu)$; and partial protection of latent hosts has a relatively small effect: without reactivation the Hopf boundary is explicit and cycles require only $\sigma(1-p)>p$. With values typical of untreated tuberculosis the model lies just above the oscillation boundary and predicts a large first outbreak, a silent period of about thirty years and damped waves over two centuries; partial treatment moves it into the oscillatory region unless cured patients can be reinfected.

\backmatter

\bmhead{Supplementary information}
The supplementary material contains the Python code, with exact integer arithmetic and no external dependencies, used for the symbolic proof of Proposition~\ref{prop:l1} (Appendix~\ref{app:l1}), together with the code for the simulations and bifurcation computations.

\bmhead{Acknowledgements}
L.M.\ is a member of the Gruppo Nazionale per la Fisica Matematica (GNFM) of the Istituto Nazionale di Alta Matematica (INdAM).

\section*{Declarations}

\begin{itemize}
\item \textbf{Funding:} No funding was received for conducting this study.
\item \textbf{Competing interests:} The authors have no competing interests to declare that are relevant to the content of this article.
\item \textbf{Ethics approval and consent to participate:} Not applicable.
\item \textbf{Consent for publication:} Not applicable.
\item \textbf{Data availability:} No new data were generated or analysed in this study; all results are produced by the models and code described in the article.
\item \textbf{Code availability:} The code used for the simulations, the bifurcation computations and the verification of Proposition~\ref{prop:l1} is provided as supplementary material.
\item \textbf{Author contributions:} All authors contributed equally to this work.
\end{itemize}

\begin{appendices}

\section{Equilibria with imperfect immunity}\label{app:eq}
With $\phi=0$ (so $N=1$) and any $\sigma_R$, $\omega$, the steady state of \eqref{eq:model} with force of infection $x=\delta i/\kappa$ is
\begin{equation*}
r=\frac{(1-\kappa)\,x}{\delta\,(1+\omega/\mu+\sigma_R x)},\qquad s_0=\frac{1+(\omega/\mu)\,r}{1+x},\qquad s_1=\frac{(1-p)\,x\,(s_0+\sigma_R r)}{\sigma x+1+\theta},\qquad i=\frac{\kappa x}{\delta},
\end{equation*}
and $x$ solves the scalar equation $\delta\big[p\,s_0+p\,\sigma_R r+s_1(\sigma+\theta/x)\big]=1$, which reduces to \eqref{eq:F} for $\sigma_R=\omega=0$. We find its roots by scanning $\ln x$ and refining with Brent's method. With disease-induced deaths the steady state is found by a fixed-point iteration in $N$.

\section{The silent period in the core model}\label{app:law}
Let $\theta=\sigma_R=\omega=\phi=0$ and $\sigma=1$, so that $(\ln i)'=\Reff-1$ in the time $\tau$. Integrating between two consecutive outbreak peaks, where $\Reff=1$, gives the area rule $\int(\Reff-1)\,d\tau=0$, which is exact. For $\eps\to0$ the outbreak takes a time $O(1)$ in $\tau$, that is $O(\kappa)$ in slow time $\mu t=\kappa\tau$, and between outbreaks $i$ is exponentially small, so that the naive and latent classes follow the slow flow
\begin{equation*}
s_0=1-(1-s_0^*)e^{-\mu t},\qquad s_1=s_1^*e^{-\mu t},
\end{equation*}
where $(s_0^*,s_1^*)$ is the state after the outbreak. Then $\Reff=R_0-C e^{-\mu t}$ with $C=R_0(1-s_0^*)-\delta s_1^*$, and the area rule in slow time gives, for the period $x=\mu T$,
\begin{equation*}
(R_0-1)\,x=C\,(1-e^{-x}).
\end{equation*}
$\Reff$ returns to 1 at $\mu t^*=\ln[C/(R_0-1)]$, well before the next outbreak. The minimum of $i$ occurs at $t^*$, and since $\ln i$ changes by $\kappa^{-1}\int(\Reff-1)\,d(\mu t)$,
\begin{equation*}
\eps\ln\frac{i_{\min}}{i_{\max}}\;\to\;(R_0-1)\,\mu t^*-C\big(1-e^{-\mu t^*}\big)=-\Big[C-(R_0-1)-(R_0-1)\ln\frac{C}{R_0-1}\Big]\equiv-\Phi<0 .
\end{equation*}
When the outbreak depletes the susceptible population, $C\to R_0$. As $R_0\to1^+$, $x\simeq C/(R_0-1)$, where $C=C(p)$ follows from the final size of an outbreak in a naive population with $\delta=1/p$; $C\approx1$ for $p\lesssim0.1$. These expressions are the leading order of an entry--exit analysis \citep{DeMaesschalck2016,Jardon2021}; at finite $\eps$ the period is shorter by a term of order $\eps$, mainly because $\Reff$ rises well above 1 during each outbreak as latent hosts accumulate.

\section{Symbolic computation of the first Lyapunov coefficient}\label{app:l1}
We use the variables $(s_0,s_1,i)$, which suffice because $N=1$ in the core model. With $L=2(1+x)(x+p)$, the Jacobian $A$ at the Hopf point of Proposition~\ref{prop:l1} and the bilinear form $B$ of the quadratic part satisfy $LA=\hat A$ and $LB=2(1+x)^3B_0$, where
\begin{equation*}
\hat A=\begin{pmatrix}-x(1-2p)(1+x) & 0 & -2(1+x)^2\\ (1-p)(1-2p)x^2 & -x(1-2p)(1+x) & 2(1-p)(1+x)\\ p(1-2p)x^2 & (1-2p)x^2 & 0\end{pmatrix},
\end{equation*}
$B_0(u,v)=\big(-t_0,\,(1-p)t_0-t_1,\,p\,t_0+t_1\big)$ with $t_0=u_iv_{s_0}+u_{s_0}v_i$ and $t_1=u_iv_{s_1}+u_{s_1}v_i$. The critical eigenvalue of $\hat A$ is $\mathrm{i}\hat\Omega=\mathrm{i}L\Omega$, with $\hat\Omega^2=x^2(1-2p)(x+2p-1)(1+x)$. All entries are polynomials in $x$ and $p$ with integer coefficients. We work in the ring $\mathbb{Z}[x,p][j]$ with $j^2=-\hat\Omega^2$, where $j$ stands for $\mathrm{i}\hat\Omega$, and never divide. The right and left critical eigenvectors are taken from cofactors of $\hat A\mp jI$; inverses of $\hat A$ and of $2jI-\hat A$ are replaced by adjugate matrices and determinants; and a complex quantity $a+bj$ in a denominator is removed by multiplying by $a-bj$, whose product $a^2+\hat\Omega^2b^2$ is a polynomial. The formula for $\ell_1$ \citep{Kuznetsov2004}, which has no cubic term here because the vector field is quadratic, then becomes a quotient of two explicit polynomials. Rescaling the eigenvector, the time and the bilinear form only multiplies $\ell_1$ by explicit positive polynomial factors, which we keep track of. Equation \eqref{eq:l1} is thus equivalent to the equality of two polynomials in $\mathbb{Z}[x,p]$, which we verified by expanding both sides; each has 584 terms. The program also checks that $\mathrm{i}\hat\Omega$ is an eigenvalue of $\hat A$ identically in $x$ and $p$, and that both eigenvector equations hold identically. The computation takes less than a second with integer polynomial arithmetic written in Python, without external libraries, and is included as supplementary material. The closed form itself was first suggested by evaluating $\ell_1$ exactly at rational points $(x,p)$.

\section{Numerical methods}\label{app:numerics}
We integrated \eqref{eq:model} in the time $\tau$, with $\ln i$ as a variable to resolve deep troughs, using LSODA with relative and absolute tolerances $10^{-10}$ and $10^{-12}$ and maximum step $0.003$--$0.01$ host lifetimes. Periods, troughs and peaks were measured on the last full cycle after discarding at least 45\% of the integration time (60--200 host lifetimes). The Hopf ceiling $\eps_c$ is the largest $\eps$ at which $E_1$ is unstable, obtained by scanning the eigenvalues of the Jacobian on a logarithmic grid $10^{-5}\le\eps\le0.5$ and refining by bisection; the thresholds $\sigma_{\min}$ and $\sigma_{R,c}$ were obtained by bisection on the existence of $\eps_c$. The first Lyapunov coefficient was computed with the standard formula for a Hopf point \citep{Kuznetsov2004}, using the exact bilinear form of the quadratic vector field (symbolically for Proposition~\ref{prop:l1}; Appendix~\ref{app:l1}), and the fold of cycles by continuing the cycle in steps of $0.5\%$ in $\eps$; a cycle was considered lost when its amplitude decreased between two consecutive windows of 60 host lifetimes. The stochastic simulations of Section~\ref{sec:finite} use binomial tau-leaping with time step $0.02$ in $\tau$, a constant population of $N$ hosts (each death replaced by a naive birth), 20 runs per parameter set and an initial introduction of 10 infectious hosts. The code reproduces the closed-form Hopf boundary of Proposition~\ref{prop:hopf} to six digits. The exit delay is the time between the last upward crossing of $\Reff=1$ before a peak and the peak. The code is included as supplementary material.

\end{appendices}

\bibliography{refs}

\end{document}